\documentclass{article}
\pdfoutput=1

\usepackage[T1]{fontenc}
\usepackage[utf8]{inputenc}
\usepackage{PRIMEarxiv}
\def\keywordname{{\bfseries\itshape Keywords}}
\usepackage{amsmath,amssymb,amsthm}
\usepackage{graphicx}
\usepackage{booktabs}
\usepackage{array}
\usepackage{enumitem}
\usepackage{xcolor}
\usepackage[authoryear,round]{natbib}
\usepackage[font=small,labelfont=bf,labelsep=period]{caption}
\usepackage{microtype}
\usepackage{lineno}
\usepackage{url}
\usepackage[colorlinks=true,citecolor=blue,urlcolor=magenta]{hyperref}
\usepackage{orcidlink}

\newif\ifreview
\reviewfalse
\ifreview
  
  \newcommand{\authnote}[1]{{\color{orange!85!black}\footnotesize\ [#1]}}
  \newenvironment{revblock}{\color{red}}{}
  
\else
  
  \newcommand{\authnote}[1]{}

\fi

\theoremstyle{plain}
\newtheorem{proposition}{Proposition}
\theoremstyle{definition}
\newtheorem{definition}{Definition}

\newcolumntype{P}[1]{>{\raggedright\arraybackslash}p{#1}}
\newcommand{\E}{\mathbb{E}}
\newcommand{\V}{\mathcal{V}}
\newcommand{\R}{\mathbb{R}}

\makeatletter
\g@addto@macro\@floatboxreset\centering
\makeatother

\begin{document}

\title{What Does Domain Knowledge Add to a Small Protein Language Model?}
\author{
  Ramayanam Naga Achyuth\,\orcidlink{0009-0009-9497-3826}\thanks{R.~N. Achyuth and H. Sehgal
  contributed equally. R.~N. Achyuth carried out this work during an internship at BITS Pilani,
  K K Birla Goa Campus, in 2026.} \\
  Centre for Life Sciences \\
  Mahindra University \\
  Hyderabad 500043, India \\
  \texttt{se24ucab008@mahindrauniversity.edu.in} \\
  \And
  Hitaeshi Sehgal\,\orcidlink{0009-0004-7697-4677}\footnotemark[1] \\
  Department of Computer Science \\
  BITS Pilani, Pilani Campus \\
  Pilani 333031, India \\
  \texttt{2024eb01152@online.bits-pilani.ac.in} \\
  \AND
  Tirtharaj Dash\,\orcidlink{0000-0001-5965-8286}\thanks{Corresponding author.} \\
  Department of CS \& IS, and APPScAI \\
  BITS Pilani, K K Birla Goa Campus \\
  Goa 403726, India \\
  \texttt{tirtharaj@goa.bits-pilani.ac.in} \\
  \And
  Nilanjana Maji\,\orcidlink{0009-0006-8446-3732} \\
  Department of Biological Sciences \\
  BITS Pilani, K K Birla Goa Campus \\
  Goa 403726, India \\
  \texttt{dola.biotech@gmail.com} \\
}
\date{}

\maketitle

\begin{abstract}
\noindent{}Protein language models (pLMs) learn from sequences alone, while much of what is known
about proteins is held in curated resources such as the Gene Ontology (GO) and UniProt. Adding such
knowledge is common; what it adds is often unclear. We give a formal account that separates
knowledge computed from the sequence, knowledge from independent evidence and knowledge that shares
its source with the labels, and that predicts a different pattern of gains for each. We tested these
patterns on ESM-2 (8M parameters) and a k-mer encoder, with three knowledge sources (a GO graph,
UniProt sequence features and biophysical descriptors) and four tasks (membrane versus soluble
localisation, enzyme commission (EC) numbers, protein abundance and secondary structure). With
ESM-2, no source gave a gain larger than the variation between random seeds on EC numbers, abundance
or secondary structure, and GO did not help localisation. On EC numbers the same GO branch
multiplied the k-mer encoder's area under the precision--recall curve by 3.6, yet left it far below
ESM-2. On localisation, UniProt features raised the weighted F1 score from 92.5 to 96.9 with ESM-2
and from 78.3 to 98.8 with the k-mer encoder. Removing the curated subcellular location, the field
the labels were derived from, and keeping every other input took ESM-2 to 91.8, below the
sequence-only model, and the k-mer encoder to 87.7, still 9.4 points above sequence alone, a gain
from inputs we did not remove one at a time. An untrained rule on one UniProt annotation reached
91.3\% accuracy, against 92.5\% for sequence alone. What knowledge adds therefore depends on its
provenance and on what the encoder can already compute. We recommend knowledge-only baselines,
removal of label-derived fields and a statement of provenance for every input.
\end{abstract}


\section{Introduction}
\label{sec:intro}

Protein language models (pLMs) such as ESM-2 \citep{lin2023esm2} and ProtTrans \citep{elnaggar2022prottrans} are trained on large sets of unlabelled protein sequences. They are now a common starting point for predicting protein properties. A pLM sees only the sequence. Much curated knowledge about proteins is stored elsewhere. The Gene Ontology (GO) describes molecular functions, biological processes and cellular components \citep{ashburner2000go,go2026}, and UniProt records sequence features such as signal peptides and transmembrane regions \citep{uniprot2025}.

\begin{figure}[t!]
\centering
\includegraphics[width=\textwidth]{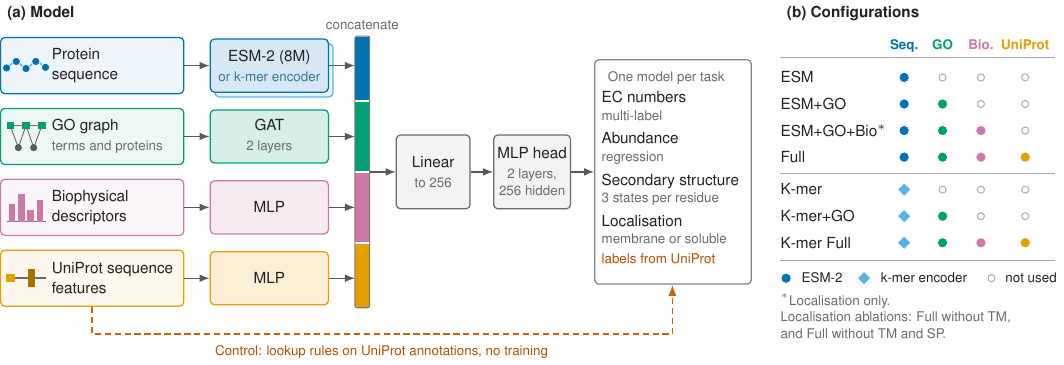}
\caption{Overview of the study. (a) Model. Each input has its own encoder branch. The branch outputs are concatenated, projected to 256 dimensions and passed to a prediction head with two layers. The GO graph links each protein to its GO terms and each term to its parent terms. A separate model is trained for each task. For secondary structure, the protein-level knowledge vectors are joined with the representation of every residue. In the k-mer models, a k-mer encoder replaces ESM-2. The branch drawn for the biophysical descriptors is the numerical branch $e_{\mathrm{B}}$ of Section~\ref{sec:model}, which takes those descriptors together with the numeric UniProt features; the branch drawn for the UniProt sequence features is the structured UniProt branch $e_{\mathrm{U}}$, which reads the textual annotation fields through token and field embeddings. The dashed path marks the control: lookup rules that predict localisation from UniProt annotations without training. The localisation labels come from the same UniProt entries. (b) Configurations. Filled markers show the branches that each configuration uses. TM, transmembrane features; SP, signal-peptide feature. Besides the two localisation ablations named in the panel, we trained both Full models without the curated subcellular-location field (Section~\ref{sec:configs}). This schematic was drawn with the assistance of Claude Opus 5 (Anthropic), which wrote the drawing code from the authors' specification; its content is the authors' own.}
\label{fig:arch}
\end{figure}

Several methods combine pLMs with such knowledge. Some add it during pretraining. OntoProtein trains with embeddings of a GO knowledge graph \citep{zhang2022ontoprotein}, KeAP adds knowledge-graph information to masked-language-model pretraining \citep{zhou2023keap}, and ProtST trains with text descriptions of proteins \citep{xu2023protst}. Others add hand-crafted or annotation-derived features to pLM embeddings at prediction time \citep{feng2025mfepre,wang2025plmatg}. These studies usually report better results than the model that uses the sequence alone. Few of them examine what the gain consists of. \citet{alam2026representation} ask a question of this kind directly: they hold the training protocol fixed and vary two factors in secondary structure prediction, frozen ESM-2 embeddings against the design of the encoder placed on top of them, and attribute almost all of the gain to the representation; retraining after the removal of training homologues of the test chains leaves a smaller gain that still stands. We ask the same kind of question of knowledge inputs rather than of architecture, with attention to where each input came from.

Where the knowledge enters also decides what must be available when the model is applied to a new protein. OntoProtein \citep{zhang2022ontoprotein}, KeAP \citep{zhou2023keap} and GOProteinGNN \citep{kalifa2024goproteingnn} build annotation graphs into pretraining; DeepGATGO \citep{li2023deepgatgo} places the ontology on the label side; ProtFAD \citep{wang2024protfad} pretrains embeddings of sequence-derived domains aligned to GO terms. The configurations we study differ: they read per-protein annotations as inputs at prediction time, and that is the setting in which an input can share its provenance with the label. Our results bear on that setting and do not contradict gains reported for the others.

A gain from added knowledge can arise in three ways. The knowledge may be computed from the sequence and only make its information easier for the model to use. It may carry information that the sequence does not, for example from experiments on the protein. Or it may come from the same database record as the label and restate part of the answer. The first kind of gain should shrink as the sequence model improves. The second is what knowledge infusion aims for. The third will not carry over to the proteins that a predictor is meant for, those without curated records. A comparison with a sequence-only model cannot tell these apart. A separate problem affects any sequence model: when the training and test sets contain closely related proteins, performance is overestimated \citep{park2012flaws,bernett2024cracking,kapoor2023leakage}.

We ran a small, controlled study of this question. We used one backbone, ESM-2 with 8M parameters, and added three kinds of knowledge in steps: a GO graph encoder, curated UniProt sequence features and biophysical descriptors computed from the sequence. A small backbone let us train all configurations within our compute budget, and added knowledge should have the most room to help when the sequence model is weak. To see whether the answer depends on the quality of the sequence representation, we repeated the comparison with a simple k-mer encoder in place of ESM-2. We tested all models on four tasks of different types and added controls aimed at the three cases above. Fig.~\ref{fig:arch} gives an overview of the model and the configurations.

We make four contributions. First, we give a formal account of what external knowledge can add to a pretrained sequence model (Section~\ref{sec:formal}). It separates knowledge derived from the sequence, knowledge from independent evidence and knowledge that shares its provenance with the labels, and it predicts a different pattern of results for each. Second, we compare three knowledge sources on four tasks, with a common architecture and training setup and two sequence encoders. Third, we add controls derived from this account: lookup rules that use the annotations without any training, removal of single branches and features, and an analysis of the overlap between GO terms and enzyme commission (EC) labels. Fourth, we provide a split of a protein abundance data set that keeps similar sequences apart, with results under both this split and a random split.

With ESM-2, none of the knowledge sources gave a gain larger than the variation between random seeds on EC numbers, abundance or secondary structure, and GO did not help localisation. On EC numbers the gap between the three ESM-2 configurations was smaller than the gap between seeds. GO lifted the k-mer encoder from an area under the precision--recall curve of 0.046 to 0.169. The k-mer encoder gained a little from the knowledge on several tasks but stayed well below ESM-2. On localisation, the UniProt features gave large gains with both encoders, and a rule on one UniProt annotation came close to the sequence-only model without any training. These features share their provenance with the labels. GO terms that are likely to restate the labels gave little usable gain, which points to our GO encoding as the limiting factor. We describe the limitations of the study in Section~\ref{sec:limitations}.

\section{Related Work}
\label{sec:related}

\subsection{Knowledge-augmented protein models}
Besides the pretraining methods above, CLEAN reshapes ESM-1b embeddings by contrastive learning on EC labels \citep{yu2023clean}, and many task-specific predictors join pLM embeddings with position-specific scoring matrices, physicochemical properties or structural features \citep{feng2025mfepre,wang2025plmatg}. Our setup is closest to these predictors: each knowledge source enters through its own encoder branch, and the outputs of the branches are joined with the pLM representation.

\subsection{Domain knowledge in deep networks}
Outside protein modelling, \citet{dash2022review} review the inclusion of domain knowledge in deep networks and group the methods by whether the knowledge changes the input data, the loss function or the model. \citet{vonrueden2023informed} classify such methods by the source and representation of the knowledge and by where it enters the learning pipeline. Examples include losses that penalise violations of logical constraints \citep{xu2018semantic}, graph neural networks whose input graphs encode symbolic relations \citep{dash2021vegnn,dash2022botgnn} and output layers that keep multi-label predictions consistent with a class hierarchy \citep{giunchiglia2020chmcnn}. \citet{xu2020usable} define a measure of the information that a model of limited capacity can use, which we apply in Section~\ref{sec:information}.

\subsection{Evaluation of protein prediction models}
TAPE \citep{rao2019tape} and PEER \citep{xu2022peer} defined standard tasks and data splits for evaluating pLMs. Close homology between training and test proteins is a known cause of overestimated performance. For predictions on pairs of proteins, \citet{park2012flaws} showed that the evaluation must separate proteins seen during training. \citet{bernett2024cracking} found that the accuracy of several sequence-based protein--protein interaction predictors drops substantially on a split without data leakage. \citet{kapoor2023leakage} list leakage between features and labels among the common causes of results that cannot be reproduced in machine-learning-based science, and \citet{kaufman2012leakage} define leakage as the use of information about the target that should not be legitimately available to the model. \citet{grimm2015circularity} found that predictors of the impact of missense variants look better than they are when the same variants, or variants of the same proteins, appear in both the training and the evaluation data. In protein function prediction, the CAFA experiments avoid such circularity by scoring predictions against annotations that accumulate after the predictions are made \citep{radivojac2013cafa}.

\section{Knowledge infusion in protein language models: a formal view}
\label{sec:formal}

This section sets out what external knowledge can add to a pretrained sequence model. It fixes notation, places our study among the ways in which knowledge can enter such a model and derives the patterns of results that different kinds of knowledge should produce. The propositions are elementary. Their use is to make precise the questions that the experiments ask.

\subsection{Setting}
\label{sec:setting}
Let $\mathcal{A}$ be the alphabet of the 20 standard amino acids and let $x \in \mathcal{A}^{L}$ be a protein sequence of length $L$. A task asks for a target $y$: a class or a set of classes for the whole protein, a real number, or one class per residue, $y = (y_1, \dots, y_L)$. A pretrained protein language model is an encoder $f_\theta$ that maps $x$ to residue vectors $f_\theta(x) \in \R^{(L+2) \times d}$, including a start and an end token. Its parameters come from masked-language-model pretraining on a large set $\mathcal{D}_{\mathrm{U}}$ of unlabelled sequences,
\begin{equation}
\label{eq:mlm}
\theta_0 \in \arg\min_{\theta} \; \E_{x \sim \mathcal{D}_{\mathrm{U}}} \, \E_{M} \Big[ -\sum_{i \in M} \log p_\theta\big(x_i \mid x_{\setminus M}\big) \Big],
\end{equation}
where $M$ is a random set of positions and $x_{\setminus M}$ is the sequence with these positions masked \citep{lin2023esm2}. A protein-level representation $e_x \in \R^{d}$ is read from the start token.

A knowledge source $j \in \{1, \dots, m\}$ supplies an object $k_j$ for each protein: a set of GO terms, a vector of annotation counts or a vector of descriptors. An encoder $g_{\phi_j}$ maps $k_j$ to a vector $e_j = g_{\phi_j}(k_j) \in \R^{d_j}$. A fusion map $F$ combines the vectors, and a head $h_\psi$ predicts the target:
\begin{equation}
\label{eq:model}
\hat{y} = h_\psi\big( F(e_x, e_1, \dots, e_m) \big).
\end{equation}
Given $N$ training examples $(x^{(n)}, k^{(n)}, y^{(n)})$ and a loss $\ell$, adaptation solves
\begin{equation}
\label{eq:adapt}
\min_{\theta, \phi, \psi} \; \frac{1}{N} \sum_{n=1}^{N} \ell\big(\hat{y}^{(n)}, y^{(n)}\big) + \lambda\, \Omega(\theta, \phi, \psi; \mathcal{K}),
\end{equation}
starting from $\theta = \theta_0$, where $\phi = (\phi_1, \dots, \phi_m)$, the parameters of $F$ are included in $\psi$, and $\Omega$ is an optional penalty derived from a body of knowledge $\mathcal{K}$.

\subsection{Where knowledge can enter}
\label{sec:routes}
\citet{dash2022review} group the ways of including domain knowledge in a deep network by what the knowledge changes: the input data, the loss function or the model. For a pretrained model, each of these can act during pretraining, in Eq.~\eqref{eq:mlm}, or during adaptation, in Eq.~\eqref{eq:adapt}. Table~\ref{tab:routes} places protein methods and our study in this grid. In the same view, the pretrained parameters $\theta_0$ are knowledge carried by the model itself: they hold what masked-language-model pretraining extracts from unlabelled sequences.

\textit{Input.} Knowledge enters through $k_j$ and the fusion map $F$ in Eq.~\eqref{eq:model}. Task-specific predictors that join pLM embeddings with profile, physicochemical or annotation features take this route \citep{feng2025mfepre,wang2025plmatg}, and so do all three of our knowledge branches, including the GO branch, whose input is a graph built from the ontology. KeAP takes this route during pretraining: it feeds knowledge-graph information to the encoder through cross-attention \citep{zhou2023keap}.

\textit{Loss.} Knowledge enters through the penalty $\Omega$ in Eq.~\eqref{eq:adapt} or through an extra pretraining objective. OntoProtein adds a knowledge-embedding objective over a GO-based knowledge graph to masked-language-model pretraining \citep{zhang2022ontoprotein}, and ProtST adds objectives that align sequences with text descriptions \citep{xu2023protst}. During adaptation, a semantic loss can penalise predictions that violate logical constraints \citep{xu2018semantic}.

\textit{Model.} Knowledge fixes part of the structure or the parameters of $g_\phi$ or $h_\psi$, for example an output layer that keeps predictions consistent with a class hierarchy such as GO \citep{giunchiglia2020chmcnn}.

Our study therefore tests the input route during adaptation. It does not test knowledge added during pretraining, and its conclusions should not be carried over to that setting without further tests.

\begin{table}[t]
\caption{Where knowledge can enter a pretrained protein model, following the grouping of \citet{dash2022review}. The examples are illustrative.}
\label{tab:routes}
\small
\begin{tabular}{@{}P{1.3cm}P{6.6cm}P{7.0cm}@{}}
\toprule
Route & During pretraining & During adaptation \\
\midrule
Input & KeAP: knowledge-graph information through cross-attention \citep{zhou2023keap} & Feature fusion with pLM embeddings \citep{feng2025mfepre,wang2025plmatg}; this study: GO graph, UniProt features and descriptors \\
Loss & OntoProtein: knowledge-embedding objective \citep{zhang2022ontoprotein}; ProtST: alignment of sequences with text \citep{xu2023protst} & Semantic loss for logical constraints \citep{xu2018semantic} \\
Model & Pretrained parameters $\theta_0$ of any pLM & Output layers consistent with a class hierarchy \citep{giunchiglia2020chmcnn} \\
\bottomrule
\end{tabular}
\end{table}

\subsection{What knowledge can add}
\label{sec:information}
Treat the sequence, the knowledge and the target as random variables $X$, $K$ and $Y$ with joint law $P$ on the benchmark. For an input $Z$, which is $X$, $K$ or the pair $(X, K)$, and a loss $\ell$, the Bayes risk is $R^*(Z) = \inf_{q} \E_P\big[\ell(q(Z), Y)\big]$, the infimum over all measurable predictors $q$.

\begin{proposition}[Derived knowledge]
\label{prop:derived}
If $K = \beta(X)$ almost surely for a measurable map $\beta$, then $R^*(X, K) = R^*(X)$.
\end{proposition}
\begin{proof}
A predictor from $X$ is also a predictor from $(X, K)$ that ignores $K$, so $R^*(X, K) \le R^*(X)$. Conversely, for any predictor $q$ from $(X, K)$, the map $x \mapsto q(x, \beta(x))$ is a predictor from $X$ with the same risk, so $R^*(X) \le R^*(X, K)$.
\end{proof}

\begin{proposition}[Log loss]
\label{prop:logloss}
For a discrete target and the log loss $\ell(q, y) = -\log q(y)$, where $q$ is a predicted distribution over $\mathcal{Y}$,
\[
R^*(X) - R^*(X, K) = I(Y; K \mid X),
\]
the conditional mutual information between $Y$ and $K$ given $X$.
\end{proposition}
\begin{proof}
Under the log loss, the Bayes risk for an input $Z$ is attained by the true conditional distribution of $Y$ given $Z$ and equals the conditional entropy $H(Y \mid Z)$ \citep{cover2006elements}. By definition, $H(Y \mid X) - H(Y \mid X, K) = I(Y; K \mid X)$.
\end{proof}

A source computed from the sequence alone, such as a set of ProtParam descriptors, therefore cannot lower the Bayes risk. Any other source can lower it only through the information that it carries about $Y$ and that the sequence does not, which is $I(Y; K \mid X)$ under the log loss.

Real models are not Bayes-optimal. A trained model is limited by the family of functions that it can represent and by the finite sample on which it is trained. \citet{xu2020usable} make the first limit precise. For a predictive family $\V$, a set of maps from inputs to distributions over $\mathcal{Y}$ that meets a mild condition given there, the predictive conditional $\V$-entropy is $H_{\V}(Y \mid Z) = \inf_{q \in \V} \E\big[-\log q[Z](Y)\big]$. Unlike Shannon information, the information that a family can use from an input can grow when the input is transformed: computation can create usable information \citep{xu2020usable}. Let $\V_X$ be the family of the sequence-only model and $\V_{XK}$ that of the model with a knowledge branch. We call
\begin{equation}
\label{eq:usable}
\Delta_{\V}(K) = H_{\V_X}(Y \mid X) - H_{\V_{XK}}(Y \mid X, K)
\end{equation}
the usable gain of $K$. We call the two families nested if every $q \in \V_X$ has a counterpart in $\V_{XK}$ that ignores $K$. This holds for our models, in which the fusion weights of a branch can be zero, and it gives $\Delta_{\V}(K) \ge 0$.

\begin{proposition}[When derived knowledge adds nothing usable]
\label{prop:closure}
Let $K = \beta(X)$ almost surely, let $\V_X$ and $\V_{XK}$ be nested, and suppose that for every $q \in \V_{XK}$ the map $x \mapsto q[x, \beta(x)]$ belongs to $\V_X$. Then $\Delta_{\V}(K) = 0$.
\end{proposition}
\begin{proof}
Under the condition, every expected log loss that $\V_{XK}$ attains from $(X, \beta(X))$ is attained by $\V_X$ from $X$, so $H_{\V_X}(Y \mid X) \le H_{\V_{XK}}(Y \mid X, K)$ and $\Delta_{\V}(K) \le 0$. Nesting gives $\Delta_{\V}(K) \ge 0$.
\end{proof}

The condition of Proposition~\ref{prop:closure} says that the sequence model can already compute $\beta$ and use it as the knowledge branch would. A transformer that attends over the whole sequence can in principle represent the amino-acid composition and the descriptors built from it. An encoder that sees one three-residue window at each position cannot represent any protein-level quantity. Derived knowledge should therefore help weak or local encoders and add little to strong ones. We do not verify the condition for the 8M ESM-2 model. Representing composition statistics in principle does not guarantee that our fine-tuned backbone and prediction head reproduce what the knowledge branch computes, so a small observed gap does not prove that the condition holds.

The second limit is the finite sample. Knowledge computed with the help of other proteins, for example GO terms assigned to a protein through its family signatures by electronic annotation \citep{camon2003goa}, brings in information from outside the training sample. Such knowledge can lower the estimation error of a model trained on $N$ examples, although, as a function of the sequence, it cannot lower the Bayes risk. The split of the excess risk of a learned model into approximation and estimation error is standard \citep{shalev2014understanding}. Knowledge that can be computed for any new protein therefore acts on the excess risk of a learned model and, by Proposition~\ref{prop:derived}, leaves the Bayes risk unchanged.

The quantities above are defined through the expected log loss over the joint target distribution, and three of our tasks depart from that setting. EC prediction uses per-label binary cross-entropy and micro-averaged AUPRC, which reflects the ranking of scores rather than their calibration; abundance uses a Huber loss and Spearman's $\rho$; secondary structure applies cross-entropy independently at each residue. Propositions~\ref{prop:logloss} and \ref{prop:closure} therefore apply directly only to the joint-target log loss, and we use them to motivate our comparisons rather than to predict exact behaviour under these task-specific measures.

\subsection{Provenance}
\label{sec:provenance}
Propositions~\ref{prop:derived} to \ref{prop:closure} concern what a source can add under the law $P$ of the benchmark. Whether a measured gain is the gain that a user will see depends on where the knowledge comes from, because the user applies the model to other proteins: those for which the target is not known. We take this to be the intended use, since it is the main reason to predict these properties from sequence. Many benchmarks take their labels from curated databases, and many knowledge sources come from the same databases.

\begin{definition}[Shared provenance]
\label{def:provenance}
A knowledge source shares provenance with the label if there is a source $C$, such as a database record, a determined structure or the result of an experiment, with
\begin{equation}
\label{eq:provenance}
Y = \lambda(C), \qquad K = \kappa(X, C),
\end{equation}
and $C$ is not available for the proteins on which the predictor is meant to be used.
\end{definition}

\begin{figure}[!htb]
\centering
\includegraphics[width=\textwidth]{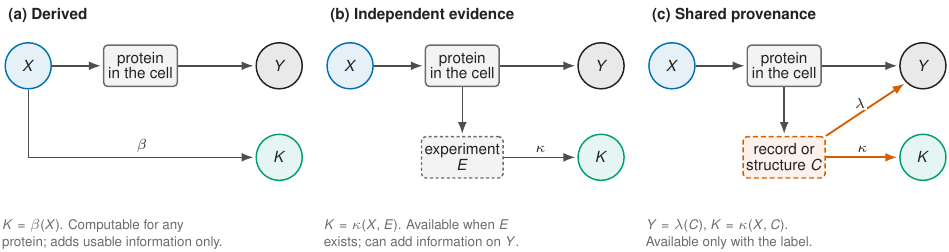}
\caption{Three kinds of knowledge $K$, by where they come from. $X$ is the sequence and $Y$ the label. (a) Derived knowledge is computed from the sequence. (b) Independent evidence comes from an experiment $E$ on the protein that is separate from the source of the label. (c) Under shared provenance, the label and the knowledge are both read from one source $C$, such as a database record or a determined structure. Dashed boxes mark sources that may be missing for a new protein; $C$ is missing whenever the label is unknown.}
\label{fig:provenance}
\end{figure}

Fig.~\ref{fig:provenance} contrasts this case with two others. In case (a), $K = \beta(X)$ is derived from the sequence, and Propositions~\ref{prop:derived} and \ref{prop:closure} apply. In case (b), $K = \kappa(X, E)$ uses evidence $E$ from an experiment that is separate from the source of the label. Such knowledge can carry information that the sequence lacks, $I(Y; K \mid X) > 0$, and it is available whenever $E$ is. In case (c), Eq.~\eqref{eq:provenance} holds. Then $I(Y; K \mid X)$ can be as large as $H(Y \mid X)$, because $K$ may restate the label. But $K$ can be computed only when $C$ exists, and then $Y$ can be read from $C$ directly. For a protein without a curated record, $K$ is missing or must be replaced by an estimate $\tilde{K} = \tilde{\kappa}(X)$ computed from the sequence, which is case (a). The gain measured on the benchmark is then not an estimate of the gain on new proteins. This is leakage in the sense of \citet{kaufman2012leakage}. Time-split evaluations avoid it by taking the inputs from a database snapshot that is older than the labels \citep{radivojac2013cafa}. Table~\ref{tab:provenance} in Section~\ref{sec:sources} assigns each of our inputs to these cases.

\subsection{Expected patterns and diagnostics}
\label{sec:signatures}
The three cases predict different patterns of results (Table~\ref{tab:signatures}). Four diagnostics follow from them, and Section~\ref{sec:controls} applies each of them.

\begin{enumerate}[label=D\arabic*.,leftmargin=*,itemsep=2pt]
\item \textit{Knowledge-only baselines.} For any rule $\rho$ that predicts $Y$ from $K$ alone, $R^*(K) \le R(\rho)$. An untrained rule therefore gives an upper bound on $R^*(K)$, the Bayes risk achievable from the knowledge alone. Under the 0--1 loss, its accuracy is a lower bound on the best accuracy that the knowledge supports. If this accuracy approaches that of the full model, the knowledge alone can explain the result.
\item \textit{Encoder contrast.} Repeating the comparison with a weaker sequence encoder separates the cases. Derived knowledge predicts a gain that shrinks as the encoder improves. Shared provenance predicts a final accuracy that hardly depends on the encoder.
\item \textit{Removal.} Removing the part of $K$ that is most directly tied to the label, by retraining without it or by removing it at inference time, shows whether a trained model relies on it.
\item \textit{Similarity-aware splits.} Label information can also reach the test set through the sequence, when test proteins have close homologues in the training set \citep{park2012flaws,bernett2024cracking}. Assigning whole clusters of similar sequences to one set controls this second path.
\end{enumerate}

A further situation lies outside the three cases: a source can carry information about the label, $I(Y; K \mid X) > 0$, and still give no usable gain, $\Delta_{\V}(K) \approx 0$, because its encoder does not make the information usable. Then removing the source, or its most informative part, changes little.

\begin{table}[!htb]
\caption{Expected patterns for the three kinds of knowledge in Fig.~\ref{fig:provenance}. A gain is the change in a test measure when the knowledge branch is added. All entries assume that the knowledge encoder makes the information usable. We treat these entries as guiding hypotheses rather than definitive signatures. Matching a row does not identify the underlying category, because in practice a small gain can also arise from redundancy with other inputs, incomplete optimisation or the design of the fusion step.}
\label{tab:signatures}
\small
\begin{tabular}{@{}P{2.6cm}P{3.9cm}P{2.1cm}P{3.0cm}P{2.1cm}@{}}
\toprule
Kind & What it can add & Strong encoder & Weak encoder & Knowledge-only rule (D1) \\
\midrule
(a) Derived & Usable information only (Props.~\ref{prop:derived} and \ref{prop:closure}) & Little or no gain & Can gain & Weak \\
(b) Independent evidence & Information absent from the sequence, $I(Y; K \mid X)$ (Prop.~\ref{prop:logloss}) & Can gain & Can gain & Moderate \\
(c) Shared provenance & Part of the label; not available for new proteins & Large gain & Large gain; accuracy close to the strong encoder & Strong \\
\bottomrule
\end{tabular}
\end{table}

\section{Data}
\label{sec:data}

\subsection{Tasks and splits}
\label{sec:tasks}
Table~\ref{tab:data} summarises the four tasks.

\textit{Localisation.} We used the binary DeepLoc task, which asks whether a protein is membrane-bound or soluble \citep{almagro2017deeploc}, with the data splits released with PEER \citep{xu2022peer}. The PEER release contains 5,161, 1,727 and 1,746 proteins in the training, validation and test sets. The PEER data files hold 8,662 rows, 28 more than these counts, because 28 sequences appear twice (23 in training, 2 in validation and 3 in testing). We needed a UniProt accession for each protein to retrieve its annotations, so we matched the sequences to the original DeepLoc release \citep{almagro2017deeploc}. Exact matching found 7,880 rows. Of the remaining 782 rows we recovered 217 by sequence alignment at a minimum of 90\% identity, with a mean identity of 95.43\% (123 training, 45 validation and 49 test proteins), and left out 565. The feature table therefore holds 8,097 rows. After dropping proteins for which a required annotation was missing, the experiments used 4,864 for training, 1,596 for validation and 1,612 for testing, 8,072 in all. About 42\% of the test proteins are membrane-bound. The DeepLoc labels were derived from UniProt subcellular-location annotations \citep{almagro2017deeploc}.

\textit{EC numbers.} We used the EnzymeCommission data set introduced with DeepFRI \citep{gligorijevic2021deepfri}, in the version distributed for GearNet \citep{zhang2023gearnet}. It contains 15,551, 1,729 and 1,919 protein chains in the training, validation and test sets, from 15,637 unique proteins. Each chain has one or more EC numbers. We used the test set at the 95\% sequence-identity cutoff and did not evaluate the stricter cutoffs \citep{zhang2023gearnet}. After dropping chains for which a required annotation was missing, the experiments used 15,272 training and 1,703 validation chains (Table~\ref{tab:data}). Of the 1,919 test chains, 31 had no GO annotation: 28 had no UniProt accession, and 3 had an accession but no GO terms. We scored every configuration that uses the GO graph on the other 1,888 chains, and the k-mer encoder alone, which does not use that graph, on the 1,891 chains that have a UniProt accession.

\textit{Protein abundance.} We took abundance values for 18,846 human proteins from the integrated whole-organism data set of PaxDb version 6.0 \citep{huang2026paxdb}, retrieved on 15 July 2026. Two accessions, ENSP00000354346 and ENSP00000378284, share an identical sequence of 847 residues, so the 18,847 rows of our table hold 18,846 distinct sequences. PaxDb does not provide a data split, so we made two. For the random split, we assigned proteins at random to the training, validation and test sets (80, 10 and 10\%). For the clustered split, we clustered the sequences with MMseqs2 \citep{steinegger2017mmseqs2} at 30\% sequence identity and 80\% coverage, which gave 12,278 clusters. We shuffled the cluster identifiers with random seed 42 and assigned whole clusters to training until 80\% of the proteins had been assigned, then to validation until 90\%, and the remaining clusters to testing, with no cluster shared between sets. Under the random split, about 29\% of all proteins had a cluster member in another set. We report results for both splits. The random-split file holds 18,847 rows and the clustered-split file 18,846; the extra random-split record is ENSP00000467141 (titin, 34,350 residues). The random split places the two accessions with the identical sequence in training and in testing respectively; the clustered split assigns both to testing. The clustered split holds 15,076 training, 1,885 validation and 1,885 test rows.

\textit{Secondary structure.} We used the NetSurfP-2.0 data \citep{klausen2019netsurfp} as provided with TAPE and PEER \citep{rao2019tape,xu2022peer}: 8,678 training chains, 2,170 validation chains and three test sets, CB513 (513 chains) \citep{cuff1999cb513}, TS115 (115 chains) \citep{yang2018sixtyfive} and CASP12 (21 chains) \citep{moult2018casp12}. Each residue is labelled as helix, strand or coil.

\begin{table}[!htb]
\caption{Tasks, splits and label sources. Counts reflect entries retained after dropping any lacking required annotations. EC and secondary-structure counts denote protein chains, with 1,888 of 1,919 EC test chains scored and the secondary-structure test set combining CB513 (513), TS115 (115) and CASP12 (21).}
\label{tab:data}
\small
\begin{tabular}{@{}llrrrP{4.9cm}@{}}
\toprule
Task & Type & Train & Valid. & Test & Split; label source \\
\midrule
Localisation & binary & 4,864 & 1,596 & 1,612 & PEER; UniProt subcellular location \\
EC numbers & multi-label & 15,272 & 1,703 & 1,888 & DeepFRI, 95\% identity; EC numbers of PDB chains \\
Abundance & regression & 15,076 & 1,885 & 1,885 & clustered, 30\% identity (shown) and random; PaxDb \\
Secondary structure & per residue & 8,678 & 2,170 & 649 & NetSurfP-2.0; DSSP on PDB structures \\
\bottomrule
\end{tabular}
\end{table}

\subsection{Knowledge sources}
\label{sec:sources}
\textit{GO.} We took GO annotations from the UniProt cross-references of each protein, retrieved on 28 July 2026, and the ontology from the GO release of 19 May 2026. We kept all three aspects, molecular function, biological process and cellular component, for every task, and we did not filter by evidence code, so electronic annotations (evidence code IEA) were included. Electronic annotations include GO terms mapped from UniProt's own subcellular-location annotations \citep{goref44} and from the EC numbers of an entry \citep{camon2003goa}.

\textit{UniProt sequence features.} We retrieved sequence features through the UniProt application programming interface on 23 July 2026. For EC numbers, abundance and secondary structure we encoded 11 values: the presence of a signal peptide, the number of transmembrane regions, the presence of a transit peptide, the presence of a lipidation site, the numbers of helices, strands and turns, the presence of a coiled coil, and the numbers of domains, motifs and regions. For localisation we added a twelfth value, a flag that is set when the number of transmembrane regions is greater than zero. The helix, strand and turn features are taken from experimentally determined structures in the Protein Data Bank (PDB) \citep{uniprot_manual}. Alongside these numeric values we retrieved seven textual annotation fields, which the structured UniProt branch reads: signal-peptide ranges, transmembrane ranges, transit-peptide ranges, topological domains, subcellular-location annotations, domain names and lipidation types. The curated subcellular location is one of these seven, so the ablation that removes it leaves the other six.

\textit{Biophysical descriptors.} We computed 36 descriptors with Biopython ProtParam \citep{cock2009biopython}, including the grand average of hydropathy (GRAVY) \citep{kyte1982gravy}, the isoelectric point, aromaticity and the instability index. All of them are functions of the sequence. For secondary structure we left out ProtParam's helix, turn and sheet fractions, which leaves 33 descriptors. These fractions count the residues of amino-acid types that tend to occur in each structure \citep{cock2009biopython}. They are computed from the composition, not from structure, and we left them out only as a precaution. For the 23 localisation sequences that contain non-standard residues (B, X, Z or U), we removed these residues before computing the descriptors and kept the proteins.

\textit{Annotation coverage on the localisation task.} Among the 8,634 PEER localisation proteins, 2,566 of the 3,177 membrane proteins (80.8\%) carry a UniProt transmembrane annotation and 2,306 (72.6\%) carry a membrane-related GO term. Of the 5,457 soluble proteins, 4,101 (75.2\%) carry a GO term for a soluble compartment. In all, 982 proteins (11.4\%) carry both membrane and soluble GO terms, as expected for a protein that has a membrane-spanning segment and a cytoplasmic domain. We kept these proteins in all experiments.

\begin{table}[!htb]
\caption{Inventory of the knowledge inputs. Retrieval dates and releases are those given above. The last column names the ablations in which the input, or part of it, was removed.}
\label{tab:inventory}
\small
\begin{tabular}{@{}P{2.3cm}P{3.5cm}P{2.6cm}P{2.9cm}P{2.5cm}@{}}
\toprule
Input & Source and release & Encoding & Configurations that use it & Removed in \\
\midrule
GO terms & UniProt cross-references, 28 July 2026; GO release 19 May 2026; all three aspects, no evidence-code filter & Graph over proteins and terms, graph attention & ESM+GO, ESM+GO+Bio, Full, K-mer+GO, K-mer Full & Catalytic-activity edges, at inference, on EC numbers \\
\addlinespace
UniProt numeric features & UniProt API, 23 July 2026; 11 values, and a twelfth transmembrane flag on localisation & Numeric, layer normalisation and a two-layer MLP & ESM+GO+Bio, Full, K-mer Full & Transmembrane count and flag, then the signal peptide as well (localisation) \\
\addlinespace
Biophysical descriptors & Computed from the sequence with Biopython ProtParam; 36 values, 33 for secondary structure & Numeric, the same branch as the UniProt numeric features & ESM+GO+Bio, Full, K-mer Full & --- \\
\addlinespace
Structured UniProt annotations & UniProt API, 23 July 2026; free text and controlled vocabulary & Token and field embeddings, mean-pooled within each of the seven fields & Full, K-mer Full & Curated subcellular location (``Full, no subcellular location'') \\
\bottomrule
\end{tabular}
\end{table}

\textit{Provenance.} Table~\ref{tab:inventory} lists the inputs, their sources, how each is encoded, the configurations that use it and the ablations that remove it. Table~\ref{tab:provenance} assigns each input to the cases of Section~\ref{sec:provenance}. The biophysical descriptors are derived knowledge. GO terms and UniProt features mix the three cases: some are computed from the sequence by electronic annotation or sequence analysis, some come from experiments, and some share their source with the labels. We did not separate them by evidence code.

\begin{table}[!htb]
\caption{Kinds of knowledge in each input, by task, in the terms of Fig.~\ref{fig:provenance}: (a) derived from the sequence, (b) independent evidence, (c) shared provenance with the labels. GO terms and UniProt features mix kinds.}
\label{tab:provenance}
\small
\begin{tabular}{@{}P{2.3cm}P{3.5cm}P{3.3cm}P{1.7cm}P{3.5cm}@{}}
\toprule
Input & Localisation & EC numbers & Abundance & Secondary structure \\
\midrule
Biophysical descriptors & (a) & (a) & (a) & (a) \\
GO terms & (a), (b); (c) for terms mapped from UniProt locations & (a), (b); (c) for terms mapped from EC numbers & (a), (b) & (a), (b) \\
UniProt features & (c): the branch reads the curated subcellular location, the field the labels were derived from, alongside (a) and (b) features & (a), (b) & (a), (b) & (a), (b); possibly (c) for helix, strand and turn counts, which come from PDB structures as the labels do, although we did not check that they come from the same entry \\
\bottomrule
\end{tabular}
\end{table}

\section{Methods}
\label{sec:methods}

\subsection{Model}
\label{sec:model}
Fig.~\ref{fig:arch}(a) shows the model. It has four branches: one for the sequence and one for each knowledge source. In the notation of Section~\ref{sec:setting}, $m = 3$ and $F$ is a linear map of the concatenated branch outputs.

\textit{Sequence branch.} We used the ESM-2 model with six layers and 8M parameters (\texttt{esm2\_t6\_8M\_\allowbreak UR50D}) \citep{lin2023esm2} and took the representation from its final layer, which has $d = 320$ dimensions. We fine-tuned all ESM-2 weights and did not use low-rank adapters. For the protein-level tasks, the protein vector $e_x$ is the final-layer vector of the start token that ESM-2 adds to every sequence. For secondary structure, the branch keeps the vector $e_{x,i}$ of every residue $i$ and drops the start and end tokens.

\textit{K-mer encoder.} As a weak sequence baseline, we replaced ESM-2 with a k-mer encoder. For localisation and abundance, we represented each sequence by the relative frequencies $c(x) \in \R^{8000}$ of its overlapping 3-mers over the 20 standard amino acids, and a learned linear layer gave $e_x = W_{\mathrm{k}}\, c(x) + b_{\mathrm{k}} \in \R^{320}$. For EC numbers and secondary structure, we added a boundary symbol at both ends of the sequence, which gives 9,261 possible 3-mers, and mapped the 3-mer centred on each residue to a learned 320-dimensional vector. Each residue therefore sees only a window of three residues, whereas the encoder used for localisation and abundance sees the whole sequence, but only as a frequency vector. For EC numbers, which are a protein-level target, the residue vectors are not pooled inside the encoder: they pass through the fusion step of Eq.~\eqref{eq:fusion}, and the prediction head then averages the fused vectors over the residue positions that the attention mask marks as valid, giving one vector per protein. The other branches, the fusion step and the prediction head were the same.

\textit{GO branch.} For each task we built a graph $G = (V, \mathcal{E})$ whose nodes $V = V_{\mathrm{P}} \cup V_{\mathrm{T}}$ are proteins and GO terms. Edges link each protein to its annotated terms and each term to its parent terms in the ontology, and every edge is used in both directions. The 320-dimensional node vectors $h_v^{(0)}$ start as small random values for GO terms and as zeros for proteins, so the graph does not use the sequence encoder and is the same for both encoders. A graph attention network (GAT) \citep{velickovic2018gat} with two layers maps the node vectors to 256 dimensions. Layer $l$ computes
\begin{equation}
\label{eq:gat}
h_v^{(l+1)} = \sigma\Big( \sum_{u \in \mathcal{N}(v)} \alpha_{vu}^{(l)}\, W^{(l)} h_u^{(l)} \Big), \qquad
\alpha_{vu}^{(l)} = \operatorname*{softmax}_{u \in \mathcal{N}(v)} \Big( \mathrm{LeakyReLU}\big( a^{(l)\top} \big[ W^{(l)} h_v^{(l)} \,\|\, W^{(l)} h_u^{(l)} \big] \big) \Big),
\end{equation}
where $\mathcal{N}(v)$ contains $v$ and its neighbours, $\|$ denotes concatenation and $\sigma$ is a non-linearity. We used the \texttt{GATConv} layer of PyTorch Geometric \citep{fey2019pyg}, with four attention heads in the first layer, averaged rather than concatenated, and one head in the second. Self-loops were added, the LeakyReLU in Eq.~\eqref{eq:gat} had a negative slope of 0.2, and a ReLU was applied between the two layers. The GO representation of a protein $p$ is the output vector of its own node, $e_{\mathrm{GO}} = h_p^{(2)}$. For this reason the graph also contains the validation and test proteins, which makes the GO encoder transductive. The task labels are not part of the graph.

\textit{UniProt and biophysical branches.} We encoded the structured UniProt annotations with learned token and field embeddings. We mean-pooled the token embeddings within each field, averaged the field representations and passed the result through a projection layer with 128 hidden units, GELU activation and dropout (0.1), which gives the UniProt vector $e_{\mathrm{U}} \in \R^{128}$. For the numerical branch we concatenated the numeric UniProt features with the biophysical descriptors, applied layer normalisation and passed them through a two-layer MLP with 128 hidden units, GELU activations and dropout (0.1) after each layer, which gives the vector $e_{\mathrm{B}} \in \R^{128}$.

\textit{Fusion and prediction.} The outputs of the branches are joined and projected to 256 dimensions,
\begin{equation}
\label{eq:fusion}
z = W_{\mathrm{f}} \big[\, e_x \,\|\, e_{\mathrm{GO}} \,\|\, e_{\mathrm{B}} \,\|\, e_{\mathrm{U}} \,\big] + b_{\mathrm{f}} \in \R^{256},
\end{equation}
where a configuration without a branch leaves out its vector. A prediction head with two layers and 256 hidden units follows. It gives two class scores for localisation, one score per EC class, one value for abundance and three class scores per residue for secondary structure. For secondary structure, the protein-level knowledge vectors are joined with the representation of every residue: $z_i = W_{\mathrm{f}} [\, e_{x,i} \,\|\, e_{\mathrm{GO}} \,\|\, e_{\mathrm{B}} \,\|\, e_{\mathrm{U}} \,] + b_{\mathrm{f}}$.

\subsection{Configurations}
\label{sec:configs}
Fig.~\ref{fig:arch}(b) lists the configurations. We compared four configurations with ESM-2: ESM (the sequence branch only), ESM+GO, ESM+GO+Bio (the sequence, GO and numerical branches, without the structured UniProt text branch) and Full (all four branches). We ran ESM+GO+Bio for localisation only. For localisation we also retrained both Full models, with ESM-2 and with the k-mer encoder, without the curated subcellular-location field of the structured UniProt branch, keeping every other input (``Full, no subcellular location''); this is the removal that D3 of Section~\ref{sec:signatures} calls for and the main ablation of the study. For localisation we further trained the ESM-2 Full model without the numeric transmembrane features, and without both the transmembrane and the signal-peptide features. With the k-mer encoder we ran the matching configurations K-mer, K-mer+GO and K-mer Full on all four tasks.

\subsection{Training and checkpoint selection}
\label{sec:selection}
We used the cross-entropy loss for localisation and for secondary structure (where padding positions were ignored), the binary cross-entropy loss for EC numbers and the Huber loss \citep{huber1964robust} for abundance,
\begin{equation}
\label{eq:huber}
\ell_\delta(y, \hat{y}) =
\begin{cases}
\tfrac{1}{2}(y - \hat{y})^2 & \text{if } |y - \hat{y}| \le \delta, \\
\delta \big( |y - \hat{y}| - \tfrac{1}{2}\delta \big) & \text{otherwise,}
\end{cases}
\end{equation}
with $\delta = 1$. All models were trained with AdamW \citep{loshchilov2019adamw} at a learning rate of $2\times10^{-5}$ and a weight decay of $10^{-4}$, without a learning-rate schedule. We did not use early stopping or class weighting. Table~\ref{tab:train} gives the batch sizes, the numbers of epochs and the checkpoint used for each task. For localisation, EC numbers and abundance, the maximum ESM-2 input length was 1,024 tokens, including the start and end tokens. For secondary structure it was 1,024 residues (1,026 tokens). Longer sequences were truncated, and for secondary structure the labels were truncated with them. We trained each configuration with three random seeds (42, 123 and 999) on one NVIDIA T4 graphics processing unit (GPU), or two GPUs for abundance.

For all k-mer models, and for the ESM-2 models on localisation, abundance and secondary structure, we report the test metrics at the epoch with the lowest validation loss. For abundance, this applies to the clustered split. For EC numbers with ESM-2, we report the final epoch. For secondary structure, each of the three test sets had its own training run with the same training and validation data, so the selected epoch can differ between test sets. For the two single-run localisation ablations, the epoch was chosen using the test set, so these two results are optimistic.

\begin{table}[!htb]
\caption{Training settings. All models used AdamW with a learning rate of $2\times10^{-5}$ and a weight decay of $10^{-4}$, without a learning-rate schedule, early stopping or class weighting.}
\label{tab:train}
\small
\begin{tabular}{@{}lllll@{}}
\toprule
 & Localisation & EC numbers & Abundance & Secondary structure \\
\midrule
Loss & cross-entropy & binary cross-entropy & Huber, $\delta = 1$ & cross-entropy \\
Batch size & 16 & 4 & 2 & 4 \\
Epochs, ESM-2 & 30 & 20 & 20 & 15 \\
Epochs, k-mer & 30 & 20 & 20 & 20 \\
Checkpoint, ESM-2 & lowest val.\ loss & final epoch & lowest val.\ loss & lowest val.\ loss \\
Checkpoint, k-mer & lowest val.\ loss & lowest val.\ loss & lowest val.\ loss & lowest val.\ loss \\
\bottomrule
\end{tabular}
\end{table}

\subsection{Controls}
\label{sec:controls}
\textit{Annotation lookup rules (D1).} For localisation we applied two rules that involve no training. The first rule calls a protein membrane-bound if UniProt lists a transmembrane region for it, and soluble otherwise. The second rule calls a protein membrane-bound if UniProt lists a transmembrane region or a signal peptide.

\textit{Encoder contrast (D2).} The k-mer configurations repeat every comparison with a weaker sequence encoder.

\textit{Removals (D3).} For localisation, the main removal retrains both Full models without the curated subcellular-location field, the field from which the labels were derived, and keeps every other input. Two further ablations of the ESM-2 Full model remove the numeric transmembrane features, and then the signal-peptide feature as well. For EC numbers, we counted the test chains whose GO annotations include a catalytic-activity term, defined as GO:0003824 (catalytic activity) or one of its descendants. We then removed every edge between a protein and such a term from the graph and evaluated the trained ESM+GO models of seeds 42 and 123 again, without retraining. The GO-term nodes and the edges between terms were kept.

\textit{Splits (D4).} For abundance, we compare the clustered split with the random split.

\subsection{Metrics}
For localisation we report accuracy, the weighted F1 score, the area under the receiver operating characteristic curve (AUROC), the Matthews correlation coefficient (MCC) \citep{matthews1975mcc} and the recall of each class. For EC numbers, let $T_n$ and $\hat{T}_n$ be the true and predicted sets of EC classes of test chain $n$, where a class is predicted when its score exceeds 0.5. We report the exact-match accuracy, the fraction of chains with $\hat{T}_n = T_n$, and the micro-averaged precision $P = \sum_n |\hat{T}_n \cap T_n| / \sum_n |\hat{T}_n|$, recall $R = \sum_n |\hat{T}_n \cap T_n| / \sum_n |T_n|$ and F1 score $2PR/(P+R)$. We also report the micro-averaged area under the
precision--recall curve (AUPRC), which does not depend on a threshold and which we treat as the
main measure for this task. For abundance we report Pearson's $r$ and Spearman's $\rho$ between predicted and measured values. We do not report error measures such as the mean absolute error, because they were not computed on the same target scale in all runs. Spearman's $\rho$ does not depend on the scale of the target, so we use it as the main measure for abundance. For secondary structure we report three-state accuracy and the macro-averaged F1 score. Values are means and sample standard deviations over the seeds stated in each table, unless we report a single run or the table lists the seeds individually.

\subsection{Software}
\label{sec:software}
We implemented the models in PyTorch with the Hugging Face Transformers library and PyTorch Geometric \citep{fey2019pyg}. We used Claude Opus 5 (Anthropic) to help debug analysis code and to write the drawing code for Fig.~\ref{fig:arch}, the schematic that summarises the study design, and we used Claude to paraphrase and improve the language of text written by the authors. Every other figure is a data visualisation drawn by our own plotting scripts directly from the run outputs released with the code. The research idea, the study design, the experiments, the analysis and the interpretation are the authors' own. The plotting scripts are included in the repository given under Data and code availability.

\section{Results}
\label{sec:results}

\begin{figure}[!htb]
\centering
\includegraphics[width=\textwidth]{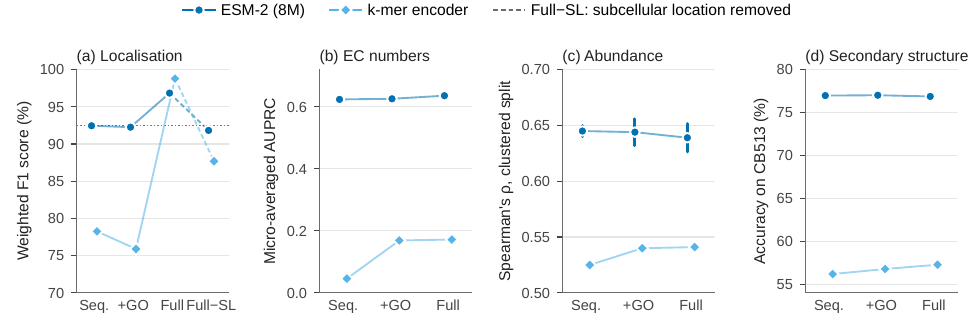}
\caption{Main results for the two sequence encoders. Seq., sequence branch only; +GO,
with the GO branch; Full, with all branches; Full$-$SL, the Full model with one input removed, the
curated subcellular location from which the localisation labels were derived. Markers are means
over three seeds and vertical lines span them. (a) Localisation, weighted F1 score; the dotted
line marks the sequence-only ESM-2 model. (b) EC numbers, micro-averaged AUPRC, which does
not depend on a decision threshold. (c) Protein abundance on the
clustered split, Spearman's $\rho$. (d) Secondary structure, accuracy on CB513.
Tables~\ref{tab:loc} to \ref{tab:ssp} give all values.}
\label{fig:results}
\end{figure}

Fig.~\ref{fig:results} summarises the results for the two encoders on the four tasks, and Tables~\ref{tab:loc} to \ref{tab:ssp} give all values.

\subsection{Localisation}
\label{sec:loc}

Table~\ref{tab:loc} shows the results. With ESM-2, adding GO did not change the F1 score (92.27 against 92.46 for ESM), and adding the numerical branch, which carries the biophysical descriptors together with the numeric UniProt features, gave 92.16. The Full model reached 96.85, 4.4 points above ESM, and had the highest recall for both classes. ESM+GO+Bio differs from Full only by the structured UniProt text branch, so the gain
comes from the textual UniProt annotations. PEER reports an accuracy of 92.40 $\pm$ 0.35 for fine-tuned ESM-1b on its full test set of 1,746 proteins \citep{xu2022peer}. Our test set is a subset of that set, so the two
numbers are not directly comparable.

The k-mer encoder alone reached an F1 score of 78.26, 14 points below ESM, and adding GO lowered it to 75.90. K-mer Full reached 98.80, above the ESM-2 Full model, although its sequence encoder is much weaker. We did not run a K-mer+GO+Bio configuration, so for this encoder we cannot separate the effect of the UniProt text branch from that of the numerical branch. With ESM-2, the numerical branch made no difference.

Because the DeepLoc labels derive from UniProt's curated subcellular-location field, which the structured UniProt branch reads as text, we retrained both Full models without that field while leaving all other inputs unchanged. With ESM-2, the weighted F1 score dropped from 96.85 to 91.83, slightly below the sequence-only baseline (92.46); with the k-mer encoder, it fell from 98.80 to 87.69, still well above K-mer alone and K-mer+GO. Removing the field also reversed the gap between the two encoders, leaving ESM-2 Full clearly ahead with non-overlapping accuracy ranges across the three seeds (Table~\ref{tab:loc}).

A random forest on the 10 numeric UniProt features that remain once the transmembrane count and flag are removed, with no sequence and no annotation text, reached an accuracy of 62.64\%. The majority class is 58\%, so those features carry little on their own.

\begin{table}[!htb]
\caption{Localisation results on the test set. Accuracy, F1 score and recall are percentages, and values are means $\pm$ sample standard deviations (seeds 42, 123 and 999 for the neural models; seeds 42, 7 and 999 for the random forest). Every neural model is evaluated at the epoch with the lowest validation loss (Section~\ref{sec:selection}) and reports a support-weighted F1 score. The random forest uses no sequence and no annotation text, only the 10 numeric UniProt features that remain after the transmembrane count and flag are removed, scored on all 1,612 test proteins. \textsuperscript{\textdagger}This row reports a macro-averaged rather than weighted F1 score, so it is not directly comparable with the rest of the F1 column.}
\label{tab:loc}
\small
\setlength{\tabcolsep}{3.5pt}
\begin{tabular}{@{}lcccccc@{}}
\toprule
 & & & & & \multicolumn{2}{c}{Recall} \\
\cmidrule(l){6-7}
Configuration & Accuracy & F1 score & AUROC & MCC & Membrane & Soluble \\
\midrule
\multicolumn{7}{@{}l}{\textit{ESM-2 encoder}} \\
ESM        & 92.50 $\pm$ 0.39 & 92.46 $\pm$ 0.38 & 0.965 $\pm$ 0.002 & 0.847 $\pm$ 0.008 & 88.01 $\pm$ 0.91 & 95.80 $\pm$ 1.17 \\
ESM+GO     & 92.31 $\pm$ 0.06 & 92.27 $\pm$ 0.06 & 0.963 $\pm$ 0.002 & 0.843 $\pm$ 0.001 & 87.38 $\pm$ 0.47 & 95.95 $\pm$ 0.38 \\
ESM+GO+Bio & 92.19 $\pm$ 0.09 & 92.16 $\pm$ 0.09 & 0.963 $\pm$ 0.000 & 0.840 $\pm$ 0.002 & 88.31 $\pm$ 0.21 & 95.04 $\pm$ 0.00 \\
Full       & 96.86 $\pm$ 0.42 & 96.85 $\pm$ 0.43 & 0.996 $\pm$ 0.000 & 0.936 $\pm$ 0.009 & 95.76 $\pm$ 1.55 & 97.66 $\pm$ 0.41 \\
Full, no subcellular location & 91.89 $\pm$ 0.48 & 91.83 $\pm$ 0.50 & 0.963 $\pm$ 0.004 & 0.835 $\pm$ 0.009 & 85.62 $\pm$ 1.69 & 96.52 $\pm$ 0.54 \\
\midrule
\multicolumn{7}{@{}l}{\textit{K-mer encoder}} \\
K-mer      & 78.39 $\pm$ 0.62 & 78.26 $\pm$ 0.49 & 0.854 $\pm$ 0.003 & 0.556 $\pm$ 0.011 & 70.96 $\pm$ 2.51 & 83.87 $\pm$ 2.93 \\
K-mer+GO   & 75.85 $\pm$ 0.71 & 75.90 $\pm$ 0.64 & 0.837 $\pm$ 0.005 & 0.510 $\pm$ 0.009 & 73.68 $\pm$ 2.16 & 77.44 $\pm$ 2.78 \\
K-mer Full & 98.80 $\pm$ 0.19 & 98.80 $\pm$ 0.19 & 0.998 $\pm$ 0.000 & 0.975 $\pm$ 0.004 & 98.93 $\pm$ 0.37 & 98.71 $\pm$ 0.32 \\
K-mer Full, no subcellular location & 87.70 $\pm$ 0.74 & 87.69 $\pm$ 0.73 & 0.947 $\pm$ 0.005 & 0.748 $\pm$ 0.015 & 84.80 $\pm$ 0.15 & 89.84 $\pm$ 1.30 \\
\midrule
\multicolumn{7}{@{}l}{\textit{No sequence encoder}} \\
Random forest, numeric features\textsuperscript{\textdagger} & 62.64 $\pm$ 0.20 & 62.16 $\pm$ 0.20 & 0.667 $\pm$ 0.001 & 0.223 $\pm$ 0.004 & 49.07 $\pm$ 0.22 & 72.62 $\pm$ 0.22 \\
\bottomrule
\end{tabular}
\end{table}

\subsection{Knowledge-only rules and removals on localisation}
\begin{figure}[!htb]
\centering
\includegraphics[width=0.95\textwidth]{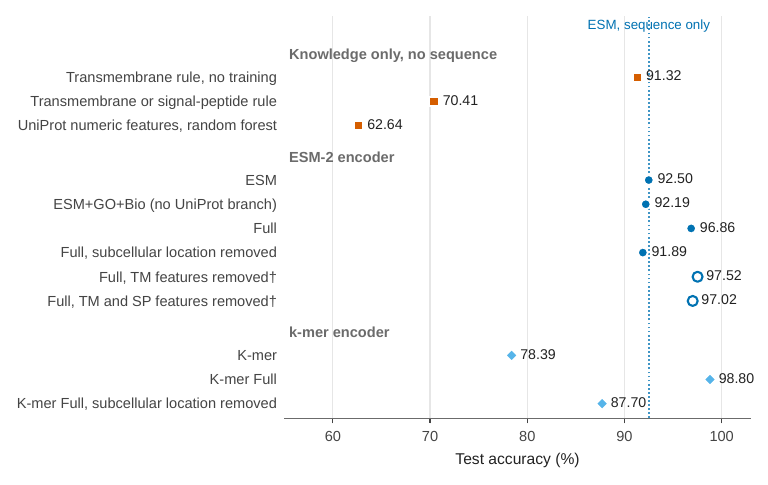}
\caption{Localisation accuracy of the knowledge-only baselines and of selected models.
The rules and the random forest use UniProt annotations and no sequence; the rules involve no
training. Filled markers are means over three seeds, with lines spanning them where wider than the
marker. Open markers ($\dagger$) are single runs whose epoch was chosen on the test set, and
neither of those two ablations removed the subcellular location. ESM+GO+Bio is marked here as
having no UniProt branch; it omits the structured UniProt text branch and keeps the numeric
UniProt features. The dotted line marks the
sequence-only ESM-2 model. TM, transmembrane; SP, signal peptide.}
\label{fig:controls}
\end{figure}

Fig.~\ref{fig:controls} shows the controls, with accuracy as the measure. The rules were scored on all 1,612 test proteins. The transmembrane rule involves no training and reached an accuracy of 91.32\% (weighted F1 score 91.13), close to the 92.50\% of ESM. By D1, the UniProt annotations alone therefore support at least this accuracy. Of the 546 test proteins with a transmembrane annotation in UniProt, 545 are labelled membrane-bound. The rule fails mainly on membrane-bound proteins that have no such annotation, and about one in five membrane-bound test proteins falls in this group. Adding signal peptides to the rule lowered the accuracy to 70.41\%, because the rule then called 349 more soluble proteins membrane-bound. These are probably secreted proteins, which carry signal peptides but count as soluble in this task.

On localisation, the numeric UniProt features include a binary transmembrane flag, which is the same input used by the first lookup rule. Removing both numeric transmembrane features (the region count and the flag) from the Full model left accuracy at 97.52\%, and removing the signal-peptide feature as well gave 97.02\% (each from a single run with its epoch chosen on the test set, so both figures are optimistic). By contrast, ESM+GO+Bio, which retains the numeric features but omits the structured UniProt text branch, reached only 92.19\%. Because neither ablation removed the curated subcellular-location field read by that text branch, the label-derived input remained available, which explains why accuracy stayed high. Dropping only the subcellular-location field and keeping every other input took the Full model to 91.89\% accuracy (Table~\ref{tab:loc}), indicating no measurable gain from the remaining features beyond the sequence alone. Only two test proteins lacked any UniProt feature annotation, and both were classified correctly.

Because the DeepLoc labels derive from UniProt subcellular-location annotations \citep{almagro2017deeploc}, which the structured UniProt branch reads as text, the weighted F1 gains of both Full models (4.4 points for ESM-2 and 20.5 for the k-mer encoder) come from an input that contains the label. Dropping only that field eliminates the entire gain for ESM-2 and accounts for 11.1 of the 20.5 points for the k-mer encoder. Whether the k-mer model's remaining 9.4-point gain reflects sequence-derived knowledge or further label-related information in other curated inputs (such as transmembrane annotations and location-mapped GO terms) remains open, because we did not ablate those inputs individually. Still, the gap between encoders matches the pattern anticipated in Table~\ref{tab:signatures}: on this task the k-mer encoder maps whole-sequence 3-mer frequencies through a single linear layer, limiting its capacity rather than its receptive field, whereas ESM-2 retains no net gain over sequence alone. Overall, both localisation results are consistent with Section~\ref{sec:formal}, and neither establishes a benefit from biological knowledge that would be available without a curated record.

\subsection{EC numbers}
Table~\ref{tab:ec} reports the per-seed results. We evaluate this task primarily by the threshold-free micro-averaged AUPRC, with the thresholded scores included as a reference operating point.

With ESM-2, no configuration consistently outperformed the others across the three seeds under this training protocol. Over the three seeds the AUPRC was $0.624 \pm 0.015$ for ESM, $0.626 \pm 0.019$ for ESM+GO and $0.636 \pm 0.016$ for Full. The spread between the three configuration means, 0.012, is smaller than the variation between seeds within a configuration, which reaches 0.019. The thresholded scores agree: the micro-F1 scores were $59.35 \pm 2.26$, $58.93 \pm 1.83$ and $59.86 \pm 1.20$, and which configuration comes first changes with the seed. All ESM-2 models had high precision (81 to 86\%) and low recall (42 to 50\%) at the threshold of 0.5, so a single threshold costs recall on this task; that is a property of the models and not of any one configuration. Published results on this data set use the protein-centric $F_{\max}$ \citep{gligorijevic2021deepfri,zhang2023gearnet}, so our numbers cannot be compared with them.

With the k-mer encoder the knowledge is what makes the task possible at all. The k-mer encoder on its own predicted no EC class above the threshold in any seed, so its precision, recall and F1 score are zero, and its exact-match accuracy of 2.22\% comes from the test chains that carry no label among the EC classes used. Its AUPRC of $0.046 \pm 0.006$ shows that it ranks the classes a little better than chance without ever becoming confident. Adding GO raised the AUPRC to $0.169 \pm 0.009$, a factor of 3.6, and the full configuration reached $0.171 \pm 0.009$. Those two differ by 0.002, well within one standard deviation, so the gain came from GO and not from the UniProt or biophysical branches. At the threshold of 0.5 the same pattern gives micro-F1 scores of $19.15 \pm 0.96$ and $18.84 \pm 1.85$, again through predictions of high precision and very low recall. Every k-mer model stayed far below every ESM-2 model.

Of the 1,888 scored chains, 1,842 (97.6\%) carry at least one catalytic-activity GO term. Removing the edges between proteins and these terms at inference time lowered the micro-F1 score of ESM+GO by 0.59 points with seed 42 (from 60.01 to 59.42) and by 0.58 points with seed 123 (from 56.82 to 56.24). This is small next to the difference between seeds. Some GO molecular-function terms are mapped from the EC numbers of an entry \citep{camon2003goa}, so some of these terms may restate the labels. The trained ESM+GO models depended little on them. Because we deleted those edges only at inference time, this check shows how much the already-trained models rely on them, rather than what EC-mapped annotations contributed during training. It is also an imperfect proxy: some catalytic-activity terms do not come from EC numbers, and EC-related cues can remain in the rest of the graph.

\begin{table}[!htb]
\caption{EC number prediction on the test set (percentages, except AUPRC). Exact match,
precision, recall and the F1 score use a threshold of 0.5; the micro-averaged area under the
precision--recall curve (AUPRC) does not depend on a threshold.}
\label{tab:ec}
\centering
\small
\setlength{\tabcolsep}{5pt}
\begin{tabular}{@{}llccccc@{}}
\toprule
Configuration & Seed & Exact match & Precision & Recall & F1 score & AUPRC \\
\midrule
ESM    & 42  & 37.61 & 82.71 & 44.70 & 58.03 & 0.607 \\
ESM    & 123 & 42.06 & 81.25 & 50.07 & 61.96 & 0.636 \\
ESM & 999 & 37.39 & 85.09 & 44.06 & 58.06 & 0.630 \\
ESM+GO & 42  & 38.51 & 85.35 & 46.28 & 60.01 & 0.611 \\
ESM+GO & 123 & 35.96 & 86.15 & 42.39 & 56.82 & 0.620 \\
ESM+GO & 999 & 39.04 & 83.98 & 46.64 & 59.97 & 0.647 \\
Full   & 42  & 41.42 & 82.21 & 48.62 & 61.11 & 0.623 \\
Full   & 123 & 38.14 & 83.07 & 45.42 & 58.73 & 0.631 \\
Full & 999 & 39.99 & 83.04 & 46.64 & 59.73 & 0.654 \\
\midrule
K-mer\textsuperscript{\textdagger} & 42 & 2.22 & 0.00 & 0.00 & 0.00 & 0.041 \\
K-mer\textsuperscript{\textdagger} & 123 & 2.22 & 0.00 & 0.00 & 0.00 & 0.052 \\
K-mer\textsuperscript{\textdagger} & 999 & 2.22 & 0.00 & 0.00 & 0.00 & 0.046 \\
K-mer+GO & 42  & 3.97 & 86.19 & 10.43 & 18.61 & 0.171 \\
K-mer+GO & 123 & 4.29 & 92.31 & 11.38 & 20.26 & 0.177 \\
K-mer+GO & 999 & 3.44 & 79.52 & 10.52 & 18.58 & 0.160 \\
K-mer Full & 42  & 3.60 & 83.27 & 9.66  & 17.31 & 0.165 \\
K-mer Full & 123 & 3.92 & 85.98 & 10.25 & 18.31 & 0.167 \\
K-mer Full & 999 & 4.50 & 89.73 & 11.83 & 20.90 & 0.182 \\
\midrule
ESM+GO\textsuperscript{*} & 42  & -- & -- & -- & 59.42 & -- \\
ESM+GO\textsuperscript{*} & 123 & -- & -- & -- & 56.24 & -- \\
\bottomrule
\end{tabular}
\par\smallskip
\begin{minipage}{0.86\textwidth}
\footnotesize Final-epoch checkpoints for the ESM-2 models, whose validation loss was still falling at the twentieth and last epoch; the k-mer models use the epoch with the lowest validation loss (Table~\ref{tab:train}). Precision, recall and F1 score are micro-averaged. Exact match is the fraction of chains whose predicted set of EC classes equals the true set. \textsuperscript{\textdagger}All configurations were scored on the 1,888 test chains that carry GO annotations, except the k-mer encoder alone, which does not use the GO graph and was scored on the 1,891 chains that have a UniProt accession. \textsuperscript{*}The trained ESM+GO models evaluated after removing the edges between proteins and catalytic-activity GO terms, without retraining; the GO-term nodes and the edges between terms were kept.
\end{minipage}
\end{table}

\subsection{Which input each model leans on}
\label{sec:explain}

\begin{figure}[!htb]
\centering
\includegraphics[width=.95\textwidth]{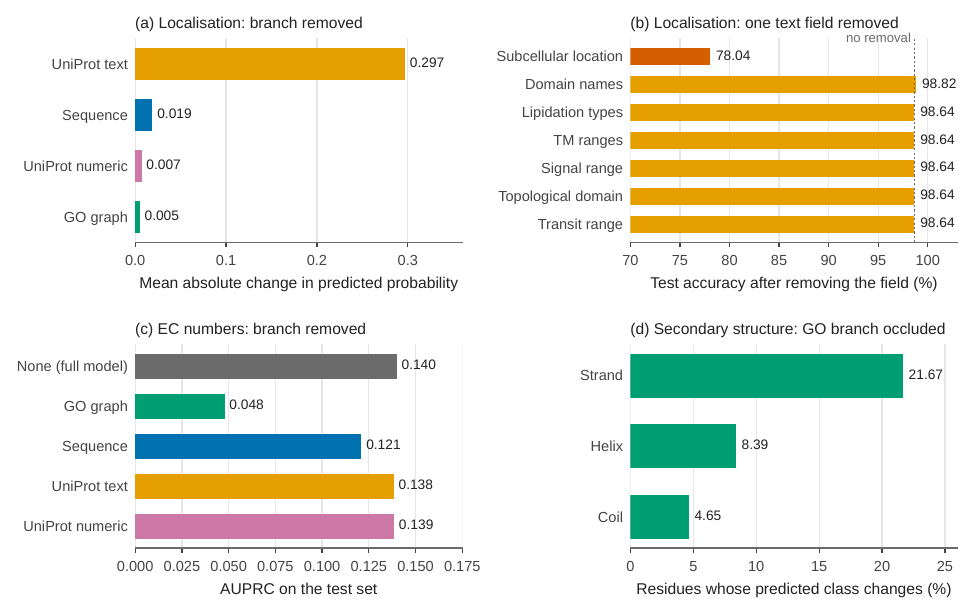}
\caption{Which input each trained K-mer Full model depends on, measured by removing one
input at a time without retraining. (a) Localisation, mean absolute change in the predicted
probability when a branch is masked. (b) Localisation, test accuracy after removing a single
UniProt text field; the dotted line is the model with nothing removed, and the highlighted field
is the one from which the labels were derived. (c) EC numbers, test AUPRC with
each branch removed, against the full model; this AUPRC is not micro-averaged and so is not
comparable with Table~\ref{tab:ec}. (d) Secondary structure on CASP12, the percentage of
residues of each class whose predicted class changes when the GO branch is occluded.}
\label{fig:explain}
\end{figure}

The results above compare configurations. Here we ask which input a
trained model relies on when it makes a prediction. We removed
one input at a time from a trained model, without retraining, and measured how far its
predictions moved. The analysis covers the K-mer Full model on each of the three classification
tasks, in the version that still receives the curated subcellular location, because that is the
model whose behaviour the preceding sections leave unexplained. Each analysis uses a single trained model. The localisation and EC analyses use the K-mer Full model trained with seed 123, at the epoch-2 checkpoint for localisation and the epoch-17 checkpoint for EC numbers, and the secondary-structure analysis uses the corresponding K-mer Full model scored on CASP12. Fig.~\ref{fig:explain} collects
the results.

\textit{Localisation.} Masking the UniProt text branch moves the predicted probability by
0.297 on average and flips 26.2\% of the predictions across the decision boundary. Masking the
sequence branch moves it by 0.019, the numerical branch by 0.007 and the GO branch by 0.005
(Fig.~\ref{fig:explain}a). The model makes almost no use of the sequence. Removing the
seven text fields one at a time shows which one matters (Fig.~\ref{fig:explain}b): removing the curated subcellular location takes the accuracy from 98.64\% to 78.04\%; removing any of the other six changes it by at most 0.18 points and leaves at most three predictions altered.
The one field that matters is the field the labels were derived from, and the drop it causes
lands within half a point of the k-mer encoder running on sequence alone (78.39\%). Retraining
without that field recovers to 87.70\% (Table~\ref{tab:loc}), so the trained model had come to
depend on it more heavily than it needed to: the knowledge in the other inputs was available, and
the model had not learned to use it while an easier route existed.

\textit{EC numbers.} On this task the ordering reverses (Fig.~\ref{fig:explain}c). Removing the GO branch lowers the test AUPRC of this run from 0.140 to 0.048, whereas masking the sequence drops it to 0.121 and removing either UniProt branch changes it by less than 0.002. Because this analysis does not use micro-averaged AUPRC, these numbers can be compared with one another but not directly with the micro-averaged figures in Table~\ref{tab:ec}. Even so, masking GO cuts the score by almost two-thirds, and in Table~\ref{tab:ec} the k-mer encoder trained without any knowledge never predicted an EC class above the 0.5 threshold. Since some GO molecular-function terms are mapped from the EC numbers of an entry \citep{camon2003goa}, the model is again leaning most heavily on the branch tied most closely to the target.

\textit{Secondary structure.} No input restates this label, and the model behaves
differently. Masking the sequence around a residue changes the predicted class at 61.2\% of the
6,786 labelled residues of CASP12; masking the GO branch changes 8.31\%, with a mean absolute
probability change of 0.011 across all residues. GO contributes little, but it is used,
and unevenly: it changes 21.67\% of strand predictions against 8.39\%
of helix and 4.65\% of coil (Fig.~\ref{fig:explain}d). Strand is also the class this model
predicts worst, so the injected knowledge is used most where the sequence signal is weakest,
as one would hope. The aggregate scores in Table~\ref{tab:ssp} do
not show this.

The three tasks show something that the performance tables do not. A model of fixed
architecture does not use its knowledge branches in a fixed way: on each task it leans on
whichever input stands closest to the target, and it will prefer a restatement of the label to
genuine knowledge whenever one is available. Where no such restatement exists, as in secondary
structure, the knowledge branch is used little and unevenly. These analyses cover one
encoder and one configuration per task, and the secondary-structure results cover 21 chains, so
we present them as observations, not as a general account of knowledge-infused models.
Appendix~\ref{app:attributions} looks inside the sequence branch itself, at which residues the
attributions of the ESM-2 Full model point to on localisation.

\subsection{Protein abundance}
On the clustered split, ESM, ESM+GO and Full performed much the same (Table~\ref{tab:abund}), with Spearman's $\rho$ at 0.645, 0.644 and 0.639 and Pearson's $r$ at 0.646, 0.652 and 0.654; all gaps stayed below the seed-to-seed standard deviations (at most 0.018 for $\rho$ and 0.029 for $r$). With the k-mer encoder, GO raised Spearman's $\rho$ from 0.525 to 0.540 (0.541 for K-mer Full), and Pearson's $r$ moved from 0.580 to 0.591 and 0.588, leaving every k-mer model well below ESM-2.

On the random split, Pearson's $r$ for the ESM-2 configurations was 0.630 (ESM), 0.647 (ESM+GO) and 0.652 (Full), and Spearman's $\rho$ was 0.623, 0.631 and 0.630. These runs were done earlier in the project, and their saved checkpoints do not match the reported epochs, so we use them only to compare the two splits. Under both splits the differences between configurations were small. The correlations under the two splits differed by at most 0.022, although about 29\% of the proteins in the random split had a cluster member in another set.

\begin{table}[!htb]
\caption{Protein abundance regression on the test set. Values are mean $\pm$ sample standard deviation. Clustered-split values are over seeds 42, 123 and 999; random-split values are over two
seeds. On the clustered split, the epoch with the lowest validation loss was used. For the random-split runs, the saved checkpoints do not match the reported epochs.}
\label{tab:abund}
\centering
\small
\begin{tabular}{@{}lcc@{}}
\toprule
Configuration & Pearson's $r$ & Spearman's $\rho$ \\
\midrule
\multicolumn{3}{@{}l}{\textit{Clustered split, ESM-2 encoder}} \\
ESM        & 0.646 $\pm$ 0.014 & 0.645 $\pm$ 0.007 \\
ESM+GO     & 0.652 $\pm$ 0.014 & 0.644 $\pm$ 0.017 \\
Full       & 0.654 $\pm$ 0.029 & 0.639 $\pm$ 0.018 \\
\midrule
\multicolumn{3}{@{}l}{\textit{Clustered split, k-mer encoder}} \\
K-mer      & 0.580 $\pm$ 0.008 & 0.525 $\pm$ 0.003 \\
K-mer+GO   & 0.591 $\pm$ 0.014 & 0.540 $\pm$ 0.003 \\
K-mer Full & 0.588 $\pm$ 0.009 & 0.541 $\pm$ 0.006 \\
\midrule
\multicolumn{3}{@{}l}{\textit{Random split, ESM-2 encoder}} \\
ESM        & 0.630 $\pm$ 0.018 & 0.623 $\pm$ 0.007 \\
ESM+GO     & 0.647 $\pm$ 0.016 & 0.631 $\pm$ 0.002 \\
Full       & 0.652 $\pm$ 0.003 & 0.630 $\pm$ 0.015 \\
\bottomrule
\end{tabular}
\end{table}

\subsection{Secondary structure}
\label{sec:ssp}
With ESM-2 the configurations differed by at most 0.18 percentage points in accuracy and 0.13 in macro-averaged F1 score on CB513 and TS115, and by 0.22 and 0.18 on CASP12, against a largest standard deviation between seeds of 0.60 (Table~\ref{tab:ssp}). The
differences between configurations are therefore smaller than the differences between seeds, and
none of the knowledge sources changed secondary structure prediction with ESM-2. PEER reports an
accuracy of 82.73 $\pm$ 0.21 on CB513 for fine-tuned ESM-1b \citep{xu2022peer}, a model with 650M
parameters. Our ESM model, with 8M parameters, reached 76.98.

The k-mer encoder stayed well below ESM-2 across all three test sets, though K-mer Full brought modest gains over K-mer alone on each one (Table~\ref{tab:ssp}). The gain was roughly a percentage point on CB513 and smaller on CASP12 and TS115, exceeding the seed-to-seed standard deviations in every case. Because the encoder sees only a three-residue window around each position, any protein-level vector adds broader context that it cannot compute itself, consistent with Section~\ref{sec:information}. Part of the gain may also come from structural annotations close to the target: the numeric UniProt features include helix, strand and turn counts taken from experimentally determined structures \citep{uniprot_manual}, the same kind of evidence behind the DSSP-based labels \citep{klausen2019netsurfp}. Because we did not check whether those counts and the DSSP labels come from the same PDB entry for a given chain, shared provenance remains unverified.

\begin{table}[!htb]
\caption{Three-state secondary structure prediction on the test sets (percentages, mean $\pm$ sample standard deviation over three seeds). Each test set had its own training run, and the checkpoint with the lowest validation loss was used. The CASP12 runs and all three seed-999 runs used a three-way split and selected the epoch on the validation set. The CB513 and TS115 runs at seeds 42 and 123 came from an earlier implementation written separately for those two benchmarks, which held out 117,264 and 26,627 residues and stopped at the fifteenth of twenty epochs; both implementations used a three-way split and selected the epoch on the validation loss. See Section~\ref{sec:limitations}.}
\label{tab:ssp}
\centering
\small
\begin{tabular}{@{}llccc@{}}
\toprule
Test set & Measure & Sequence only & With GO & Full \\
\midrule
\multicolumn{5}{@{}l}{\textit{ESM-2 encoder}} \\
CB513 & Accuracy & 76.98 $\pm$ 0.31 & 77.02 $\pm$ 0.27 & 76.88 $\pm$ 0.33 \\
       & Macro-F1 & 76.17 $\pm$ 0.31 & 76.16 $\pm$ 0.27 & 76.16 $\pm$ 0.28 \\
TS115  & Accuracy & 79.79 $\pm$ 0.23 & 79.70 $\pm$ 0.14 & 79.61 $\pm$ 0.15 \\
       & Macro-F1 & 78.73 $\pm$ 0.18 & 78.72 $\pm$ 0.25 & 78.60 $\pm$ 0.17 \\
CASP12 & Accuracy & 72.60 $\pm$ 0.47 & 72.71 $\pm$ 0.57 & 72.49 $\pm$ 0.09 \\
       & Macro-F1 & 71.72 $\pm$ 0.48 & 71.86 $\pm$ 0.60 & 71.68 $\pm$ 0.20 \\
\midrule
\multicolumn{5}{@{}l}{\textit{K-mer encoder}} \\
CB513 & Accuracy & 56.19 $\pm$ 0.09 & 56.78 $\pm$ 0.08 & 57.28 $\pm$ 0.19 \\
       & Macro-F1 & 51.58 $\pm$ 0.26 & 52.42 $\pm$ 0.26 & 53.80 $\pm$ 0.22 \\
TS115  & Accuracy & 58.07 $\pm$ 0.04 & 58.07 $\pm$ 0.25 & 58.43 $\pm$ 0.08 \\
       & Macro-F1 & 52.63 $\pm$ 0.25 & 52.51 $\pm$ 0.20 & 53.42 $\pm$ 0.30 \\
CASP12 & Accuracy & 55.39 $\pm$ 0.43 & 55.63 $\pm$ 0.31 & 56.09 $\pm$ 0.22 \\
       & Macro-F1 & 50.00 $\pm$ 0.45 & 51.06 $\pm$ 0.17 & 51.91 $\pm$ 0.08 \\
\bottomrule
\end{tabular}
\end{table}

\section{Discussion}
\label{sec:discussion}

\subsection{What the knowledge added}
Across four tasks and two sequence encoders, the added knowledge gave one large improvement, on localisation. Section~\ref{sec:formal} gives three readings of a gain, and the results can be set against them (Table~\ref{tab:signatures}).

\textit{Derived knowledge.} The biophysical descriptors are computed directly from the sequence, so Proposition~\ref{prop:derived} rules out any drop in Bayes risk and Proposition~\ref{prop:closure} implies no usable gain when the sequence model can already compute and use them. On localisation, adding the numerical branch (these descriptors together with the numeric UniProt features) left ESM-2 unchanged, with a weighted F1 of 92.16 against 92.27 for ESM+GO. Once the subcellular-location text was removed, K-mer Full still stayed 9.4 weighted F1 points above K-mer alone (Table~\ref{tab:loc}). Other GO and UniProt inputs were still active in that run, so we cannot credit all 9.4 points to derived knowledge. Even with access to the full sequence, though, the localisation k-mer encoder maps 3-mer frequencies through a single linear layer, so limited capacity still gives extra inputs room to help. On secondary structure, K-mer Full gained about a percentage point in accuracy on CB513 and less on CASP12 and TS115, while ESM-2 stayed within seed-to-seed variation (Table~\ref{tab:ssp}). There the encoder sees only one three-residue window at each position, so it cannot compute protein-level context on its own.

\textit{Shared provenance.} The UniProt branch on localisation reads the curated subcellular
location, the field from which the DeepLoc labels were derived, so the knowledge and the label
come from one record in the strongest sense: the label is in the input as text. Every part of the
expected pattern follows. A rule on one annotation, with no training, came within 1.2 points of
the accuracy of ESM. The gains were large with both encoders. The k-mer Full model, built on a
much weaker encoder, did as well as the ESM-2 Full model. Removing that one field settles the
magnitude: with ESM-2 the F1 score falls from 96.85 to 91.83, below the 92.46 of the sequence-only
model, so the entire gain was the label text; with the k-mer encoder it falls from 98.80 to 87.69,
and the two encoders, which had been within two points of each other, separate by four, with
ESM-2 now ahead. A random forest on the numeric UniProt features alone, with no sequence and no
annotation text, reaches 62.64\% accuracy
against a 58\% majority class, which is the same conclusion reached from the other direction. The
part of the k-mer gain that survives this removal, 9.4 points over K-mer alone, comes from the
inputs that remained, which we did not remove one at a time; the paragraph on derived knowledge
above and Section~\ref{sec:explain} discuss what it may consist of.

\textit{Information present but not used.} GO is the most instructive case. On localisation, about 73\% of membrane proteins carry a membrane-related GO term, and many GO cellular-component annotations in UniProt are mapped from UniProt's own subcellular-location annotations \citep{goref44}, the source of the DeepLoc labels. On EC numbers, 97.6\% of the scored chains carry a catalytic-activity term, and some molecular-function terms are mapped from EC numbers \citep{camon2003goa}. The GO branch therefore had access to information closely tied to the labels on both tasks. Yet it gave no gain in F1 score with ESM-2, it lowered the F1 score of the k-mer encoder on localisation, and the trained ESM+GO models depended little on the catalytic-activity terms. In the terms of Section~\ref{sec:information}, $I(Y; K \mid X)$ was probably large, while the usable gain $\Delta_{\V}(K)$ of our GO branch was small. For GO, the limit lay in how we encoded the knowledge. Section~\ref{sec:explain} supports this reading: the model does not simply ignore GO. On EC numbers the GO branch is the input the k-mer model depends on most, and on secondary structure masking it changes 21.67\% of strand predictions against 4.65\%
of coil. The branch is used, but with our encoding what it adds does not show in the aggregate
scores.

\textit{Weak encoders and the remaining tasks.} On abundance and secondary structure, the added knowledge gave the k-mer encoder small gains, while with ESM-2 the differences between configurations stayed within the variation between seeds. On EC numbers, no ESM-2 configuration separated from another by more than the variation between seeds, on the thresholded scores or on the AUPRC. One reading is that, for these tasks, the pLM already captures much of what GO and the descriptors offer. Another is that the knowledge carried little extra information about these targets. Our experiments do not separate the two. The localisation result also bears on cost. With the label text in the input, K-mer Full matched the ESM-2 Full model at a fraction of its training cost, which suggests that a cheap encoder plus curated knowledge is a substitute for a pretrained one. Once the field is removed the k-mer model
sits 4.8 points below sequence-only ESM-2, and that conclusion no longer holds. Cost comparisons
between encoders therefore depend on what the inputs contain.

\subsection{Why GO added little}
Several factors may explain why GO did not improve the results with ESM-2. GO annotations are incomplete. The information they carry may overlap with what the pLM already captures from the sequence. Our GO encoder starts every term from a random vector, so it must learn what each term means from the task labels alone, and terms that are attached to few training proteins give it little to learn from. Joining the outputs of the branches may also be too simple a way to combine them. Each factor has a test that would isolate it, and we ran none of them: initialising the term vectors from the ontology structure or from the text definitions of the terms would test the encoder, restricting the graph to terms with experimental evidence codes would test annotation quality, and replacing concatenation with attention from residues to terms would test the fusion step.

\subsection{Biological interpretation}
Protein language models are now used for structural modelling, functional annotation, de novo protein engineering and molecular interaction mapping \citep{leclercq2026plm}. Most of these models rely on the transformer, which uses self-attention to relate every residue in a sequence to all the others and so captures the broader sequence context \citep{rives2021biological}. Explicit biological domain knowledge, such as physicochemical properties of amino acids, secondary structure priors, evolutionary conservation profiles or functional site annotations, is often proposed as an inductive bias for such models, particularly for compact ones, which have less capacity to learn these regularities from the sequence alone. Our results let us test where this expectation holds.

Protein function also depends on the three-dimensional fold, surface electrostatics and conformational dynamics \citep{vlachakis2014electrostatic}. Residues separated by hundreds of positions in the sequence frequently converge in three-dimensional space to form catalytic triads, ligand-binding pockets or allosteric regulatory sites. A small sequence model may struggle to resolve such long-range dependencies, and structural or contact-map priors are one way to supply them, by telling the model which residues are close in space, so that it need not infer this from the sequence. We did not test such priors here, and leave them for future work.

GO annotations are the most direct encoding of function that we tested, and there are biological reasons to expect them to help. Distinct evolutionary lineages often arrive at similar biochemical functions through convergent evolution, so that proteins with little sequence identity perform the same role \citep{riziotis2025convergent}, and a model that relies on sequence similarity may fail to group such proteins. Molecular function terms could, in principle, map these disparate sequence motifs onto shared mechanisms such as catalytic activity or specific ligand binding. Primary sequence alone rarely reveals the physiological environment in which a protein operates, and cellular component and biological process terms could separate biochemically similar proteins that operate in different environments, such as extracellular matrix proteins and nuclear transcription factors, or housekeeping metabolic enzymes and stress-response paralogues \citep{ashburner2000go}. Our results do not show these benefits. With ESM-2, the GO branch gave no gain larger than the variation between seeds on any of the four tasks (Section~\ref{sec:results}). On localisation, ESM+GO reached an F1 score of 92.27 against 92.46 for ESM (Table~\ref{tab:loc}), although most membrane proteins carry a membrane-related GO term. On EC numbers, where catalytic-activity terms are closely related to the labels, GO left the ESM-2 AUPRC within the variation between seeds, 0.626 against 0.624 (Table~\ref{tab:ec}), although the same branch raised the k-mer AUPRC by a factor of 3.6. With the k-mer encoder, GO lowered the localisation F1 score from 78.26 to 75.90, and the knowledge branches gave only small gains on abundance and secondary structure, leaving every k-mer model well below ESM-2. Since the GO terms of these proteins carry much of the information that the labels hold, the lack of gain points to the way our model encoded GO, as discussed above. Whether a different encoding would recover the effects of convergent evolution and cellular context described here remains to be tested.

Similar arguments apply to biophysical descriptors. Hydropathy \citep{kyte1982gravy}, side-chain volume, polarity and net charge underlie conservative and radical amino acid substitutions, and hydrophobic packing and hydrogen bonding shape secondary structure and solvent accessibility. Residue-level descriptors of this kind could, in principle, let a compact model recognise amphipathic helices, buried hydrophobic cores and charged surface patches from local physicochemical patterns. The descriptors in our study, however, were computed for the whole protein, and adding the numerical branch that carries them, together with the numeric UniProt features, made no difference to ESM-2 on localisation (F1 score 92.16 against 92.27 for ESM+GO). With ESM-2, none of the knowledge sources changed secondary structure prediction. With the k-mer encoder, the knowledge branches together raised secondary structure accuracy slightly, but we did not run a K-mer+GO+Bio configuration, and part of this gain may come from the UniProt counts of helices, strands and turns, which may share their source with the labels, although we did not verify this. We therefore cannot attribute it to the biophysical descriptors.

The one large gain that we observed, on localisation, came from curated UniProt sequence features drawn from the same records as the labels, and it does not by itself show that either model learned to use biological knowledge.

\subsection{Recommendations}
Five practices follow from the account in Section~\ref{sec:formal} and from these results. First, when annotation-derived features are used as input, report a baseline that uses the annotation features alone, such as a lookup rule or a classifier on these features (D1). Second, state the source of each input feature next to the source of the labels, and say which features could be computed for a protein that has no curated record. Third, repeat the comparison with a weaker encoder (D2): a gain that brings both encoders to the same accuracy points to the knowledge as its source. Fourth, where a field can be named from which the labels were derived, remove that field alone and rerun (D3); on our localisation task this single removal showed how much of the gain the label-derived field itself supplied, which no comparison against a sequence-only model could do. Fifth, when a data set has no official split, use a split that keeps similar sequences apart (D4). In our abundance data the choice of split changed the correlations by at most 0.022, so this last advice rests on earlier work \citep{park2012flaws,bernett2024cracking}. Where curated knowledge must be used as input, a time split, with inputs taken from a database snapshot that is older than the labels, avoids shared provenance \citep{radivojac2013cafa}.

\subsection{Limitations}
\label{sec:limitations}

\textit{Scope of the claims.} We tested one route by which knowledge can enter a pretrained model, the input route during adaptation (Section~\ref{sec:routes}), with one small backbone on four tasks. Nothing here speaks to knowledge added during pretraining, which is where OntoProtein, KeAP and ProtST act. Our account predicts that derived knowledge helps weak encoders and fades as encoders improve, and we sample two points on that curve, ESM-2 with 8M parameters and a k-mer encoder. Two points show the pattern. They do not locate where it turns, and a larger pLM may behave differently again.

\textit{Reading a result of no gain.} Our central negative finding, that GO added little to ESM-2, has two readings that these experiments do not separate: the information may not be there, or our GO branch may fail to make it usable. Table~\ref{tab:signatures} sets out expected patterns rather than a test, so matching a row does not identify the kind of knowledge at work. Redundancy between inputs, incomplete optimisation and the design of the fusion step can each produce a small gain. The propositions themselves concern Bayes risks and population quantities under the log loss, and three of our four tasks are scored by other measures.

\textit{How far the provenance result carries.} One task and one field produced the large effect: localisation, and the curated subcellular location from which the DeepLoc labels were derived. That case shows that shared provenance can account for most of a reported gain. It does not show how often this happens across protein benchmarks. We also left the remedy we recommend untested. A time split, with inputs taken from a database snapshot older than the labels, is the control that would settle such a case, and we did not run one.

\textit{Statistical basis.} Our gains are estimates from two or three seeds on one split per task, and the two single-run localisation ablations had their epochs chosen on the test set. Checkpoints were selected by hand as the epoch with the lowest validation loss, without early stopping. Some runs differ in length: the CB513 and TS115 columns of Table~\ref{tab:ssp} average over runs of unequal length from two implementations, and we have no repeated ESM-2 runs for EC numbers, so their run-to-run variation cannot be separated from the variation between seeds.

\section{Conclusion}
\label{sec:conclusion}

What domain knowledge adds to a protein language model depends on where the knowledge comes from and on what the sequence model can already compute. With a common architecture and training setup, the knowledge we added, as encoded here, did not improve a small protein language model on three of the four tasks. On EC numbers no ESM-2 configuration consistently outperformed the others, even on a measure that does not depend on a decision threshold. The same knowledge improved a k-mer encoder but left it far below the protein language model. On localisation both encoders gained, and one input carried the gain: the curated subcellular
location, the field the labels were derived from. Removing it alone took the protein language
model below its sequence-only score, while the k-mer encoder kept 9.4 points over sequence alone
from the inputs that remained. Whether that remainder is knowledge the weaker encoder could not
compute for itself, or further annotation tied to the label, we did not determine, because we did
not remove those inputs one at a time. GO terms that are likely to
restate the labels were barely used, which suggests that our encoding limited what GO could add.
Studies that add annotation-derived knowledge to protein models should report baselines that use
the annotations alone, remove the fields their labels were derived from, and state the provenance
of each input.

\section*{Author contributions}
Ramayanam Naga Achyuth: Data curation, Software, Writing -- review \& editing. Hitaeshi Sehgal: Data curation, Software, Writing -- review \& editing. Tirtharaj Dash: Conceptualisation, Methodology, Formal analysis, Investigation, Supervision, Project administration, Writing -- original draft, Writing -- review \& editing. Nilanjana Maji: Writing -- original draft (biological interpretation and discussion), Writing -- review \& editing.

\section*{Funding}
This research did not receive any specific grant from funding agencies in the public, commercial or not-for-profit sectors.

\section*{Competing interests}
The authors declare that they have no known competing financial interests or personal relationships that could have appeared to influence the work reported in this paper.

\section*{Ethics approval and consent to participate}
Not applicable. This study used only publicly available data and did not involve human participants or animals.

\section*{Data and code availability}
Code, processed data and the explanation analyses are available at
\url{https://github.com/MAHI-Group/small-plm}. UniProt annotations were retrieved on 23 July 2026 and GO annotations on 28 July 2026 (GO release of 19 May 2026).

\section*{Use of generative AI and AI-assisted technologies}
During the preparation of this work, the authors used Claude (Anthropic), including Claude Opus 5, in order to paraphrase and improve the language of text written by the authors, to help debug analysis code and to write the drawing code for Fig.~\ref{fig:arch}. The research question, the experimental design, the experiments, the analysis and the conclusions are the authors' own. After using this tool, the authors reviewed and edited the content as needed and take full responsibility for the content of the published article.

\section*{Acknowledgements}
The authors thank Abhiram S.\ for his contributions to the benchmark analysis and data preparation in the early phase of this work.

\appendix
\section{Residue attributions}
\label{app:attributions}

For six correctly predicted membrane proteins, we computed layer integrated gradients \citep{sundararajan2017ig} for each residue. We used the Full model with ESM-2 (seed 42). Attributions were computed at the input embedding layer of ESM-2, with an all-zero embedding as the baseline, the predicted membrane class as the target and 32 integration steps. We averaged the attributions over sliding windows of seven residues, kept the highest-scoring windows that do not overlap and compared the top window with the UniProt feature annotations of each protein (Table~\ref{tab:expl}). For GlcNAcT-I from \textit{Arabidopsis thaliana} (Q9XGM8) and TVP15 from yeast (Q03860), the top window overlaps an annotated transmembrane helix. For the rat ceramide glucosyltransferase (Q9R0E0), the window covers residues 1 to 7, next to the helix that begins at residue 11. For LIME1 (Q9H400) and the RYamide receptor (P25931), the window lies in a region outside the membrane, and the glycosylphosphatidylinositol-anchored alkaline phosphatase (P83456) has no annotated helix. Six examples do not support a general statement about the attributions. A systematic test across all membrane proteins in the test set, compared with randomly placed windows, is left for future work.

\begin{table}[!htb]
\caption{Top-scoring sequence windows for six correctly predicted membrane proteins, compared with UniProt annotations. Residue numbering follows UniProt.}
\label{tab:expl}
\centering
\small
\begin{tabular}{@{}llll@{}}
\toprule
UniProt & Protein & Window & Annotation at window \\
\midrule
Q9XGM8 & GlcNAcT-I & 20--26 & transmembrane helix 7--24 \\
Q03860 & TVP15 & 48--54 & transmembrane helix 36--56 \\
Q9R0E0 & Ceramide glucosyltransferase & 1--7 & lumenal 1--10; transmembrane helix 11--32 \\
Q9H400 & LIME1 & 41--47 & cytoplasmic 28--295; transmembrane helix 7--27 \\
P25931 & RYamide receptor & 11--17 & extracellular 1--105 \\
P83456 & Alkaline phosphatase & 358--364 & GPI-anchored; no transmembrane helix \\
\bottomrule
\end{tabular}
\end{table}

\bibliographystyle{plainnat}
\bibliography{references}

\end{document}